# When GPU Price Measures Disagree: A Multi-Source Analysis of Benchmark Sensitivity

Jooya Wong*
Chongqing College of Mobile Communication
Chongqing, China
jooyawong@cqytxy.edu.cn

Genliang Liu
Chongqing College of Mobile Communication
Chongqing, China
liugenliang@cqytxy.edu.cn

Huaizhi Cao
Chongqing Artificial Intelligence Society
Chongqing, China
13808380016@139.com

**Abstract—**Identical GPU rental quotes can support opposite conclusions about whether compute is getting cheaper or dearer. We quantify how much of an observed GPU price trend is a property of the quotes and how much is a property of the measurement rule, using five heterogeneous sources: a grouped marketplace panel of 756,152 observations, a cloud price aggregation series, a research-curated provider panel, a published composite index and a provider-region quote panel. On one H100 sample whose five strata are all present in both endpoint months, six standard statistics move the measured change from a cross-sectional median of -16.5% to a fixed basket of +30.3% between August and October 2026; the median falls only because rank crossings move it to a different stratum. In a separate provider-region panel, nine completed weeks from September to November 2026 give a median listed price of -11.0% alongside a matched index of +7.4% while the panel grows from 20 to 37 quotes; changing cross-sectional levels and matched-quote movements therefore diverge through a second mechanism, one distinct from the rank reversal. We separate results that hold across rules, sources and windows from results that hold only locally.

## I. INTRODUCTION

Whether GPU compute is becoming more or less expensive is a question with several published answers that disagree. The disagreement is usually attributed to data: providers, regions, contract terms, vintages. This paper shows that much of it originates in the measurement rule. Holding the quotes fixed (one panel, five strata present in both endpoint months, the same observed days), the aggregation rule alone moves the measured change in the H100 price from -16.5% to +30.3% between August and October 2026. The market moved once; two statistics moved in opposite directions.

Price-index theory treats such gaps as a design property. Fisher [1] proposed a system of tests for index-number formulae and evaluated the main candidates against them; later work showed that the tests conflict with one another, and the CPI Manual [2] codifies the resulting menu of elementary and weighted aggregations. Matched-model comparison is the standard response to turnover [3], and the scanner-data literature documents how chaining, weighting and entry interact [4]–[8]. The moving-block bootstrap [9], [10] supplies interval estimation, and the IOSCO disclosure principles [11] frame what a benchmark ought to publish. Cloud pricing has its own tradition: Shastri and Irwin [12] define an aggregate spot index and show that aggregation stabilises individual prices, and Bandi and Su [13] treat compute as an asset whose forward prices embed a risk premium. Both ask what the price is. We ask what a reported change is. The GPU price sources used here [14]–[18] report a level and, in several cases, a methodology note; what they generally leave implicit is how far the headline change moves when the measurement choices behind it move. Limited systematic evidence therefore exists on how alternative measurement choices affect the direction of reported GPU rental price changes across heterogeneous observational data, and that is the gap addressed here.

Three questions follow. RQ1 (benchmark divergence): on strictly comparable GPU quotes, do defensible benchmark rules produce materially different, or opposite, price trends? RQ2 (measurement mechanisms): through which channels (coverage, stratum ordering, choice of statistic, market boundary) does the rule reach the answer? RQ3 (multi-source robustness): across sources that differ in observation unit, product coverage and price definition, which findings reproduce, and which are artefacts of granularity, window or product class?

The contribution is threefold. First, a same-sample ladder: six statistics on one five-stratum sample whose membership is identical at both endpoints, so entry and exit are ruled out. Second, a named mechanism: the median is an order statistic, and a change in the identity of the median stratum can reverse its sign against every weighted aggregate of the same units. Third, a multi-source test on four sources in a strictly common calendar window, plus a provider-region panel whose own file carries both a cross-sectional median and a matched index and reports them moving in opposite directions under expanding coverage.

## II. DATA AND MEASUREMENT

### *A. Sources, observation units and source types*

Five sources enter the analysis and are cited by the neutral identifiers S1–S5 of Table I; bibliographic identities are in [14]–[18]. They differ in kind: four types are distinguished before any comparison. Type A, marketplace-derived observations (S1): rental-marketplace listings grouped into strata by a third-party export. Type B, aggregated public quotes (S2): list prices collected across providers, grouped by GPU model and billing type, so the unit is a product, with provider identity pooled into it. Type C, a historical research panel (S3) built from public sources at provider level. Type D, published benchmarks (S4, S5): an index level and a provider-region panel whose construction rules belong to their publisher.

Independence is counted at the publisher and at the upstream source; a file-level count would double-count it, since a screened variant of S1 is the same source and S5's longer history reconstructs a public catalogue from an existing publisher. Products stay separate: a spot quote, a list price and a marketplace ask are different objects. S1 holds 756,152 daily rows over 138 models; its unit is a stratum (a datacenter flag crossed with a size band), and its price the median listed ask of the stratum-day, gauged by GPU count. We use “stratum” for this unit and reserve “cell” for the underlying field. For the H100 SXM this leaves five occupied strata, all present in August and October 2026, with 31 observed days in August and 30 or 31 in October; September 2026 is missing its first seven days for every model, a gap returned to in Section IV. S1 comprises licensed, marketplace-derived GPU rental listings obtained through a third-party data provider [14]. Access to the underlying observations requires authorization from the provider. The processing pipeline audits the export, separates verified and unrented listing subsets, aggregates the median listed ask (USD per GPU-hour, including platform fees) by date, GPU model and stratum, applies the six comparison rules, and uses only observed endpoints. The supplement provides code and frozen summaries for numerical verification; full pipeline reproduction requires authorized source inputs.

**TABLE I.**
**SOURCE TYPES AND OBSERVATION UNITS**

| ID | Data structure | Observation unit | Coverage and frequency | Analytical role |
| --- | --- | --- | --- | --- |
| S1 | Grouped marketplace panel, third-party export [14] | stratum = datacenter flag × size band (1–3, 4–7, 8+) | daily, 2022-10 to 2026-11 | same-sample rule ladder, III-A |
| S2 | Cloud price aggregation series [15] | GPU model × billing type, pooled over providers | weekly, 2025-05 to 2026-11 | cross-source comparison, III-D |
| S3 | Historical provider-level research panel [16] | provider × GPU × segment | monthly, 2023-01 to 2026-09 | interval estimates, IV-A |
| S4 | Published composite index [17] | published index level | hourly, 90-day window | composite contrast, III-D |
| S5 | Provider-region quote panel; matched index [18] | (provider, region) matched panel | weekly, 2026-09 to 2026-11 | level vs matched change, III-E |

S1 contains listed asking prices; transactions lie outside it, and source-derived rows are subject to licensing. S5 reconstructed history counts within the same source.

### *B. Six aggregations of one sample*

Let c index the five strata and let p(c,t) be the stratum ask in month t. Two statistics are both reported in prose as “the median price change”, yet they differ in the order in which the median and the division are applied. The ratio of medians first summarises each month by its median stratum ask and then divides,

$$R_t = \frac{\mathrm{med}_c(p_{c,t})}{\mathrm{med}_c(p_{c,0})} \tag{1}$$

whereas the median of price relatives first divides each stratum's October ask by its August ask and then takes the median,

$$M_t = \mathrm{med}_c \left(\frac{p_{c,t}}{p_{c,0}}\right) \tag{2}$$

$R_t$ follows the stratum occupying the median rank; $M_t$ aggregates within-stratum price relatives. Two other rules use the matched set B and supply gauge g:

$$J_{0,t} = \exp\left[\frac{1}{|B|}\sum_{c \in B} \ln\left(\frac{p_{c,t}}{p_{c,0}}\right)\right] \tag{3}$$

$$P_t^{\mathrm{SW}} = \frac{\sum_{c \in B} g_{c,t}\, p_{c,t}}{\sum_{c \in B} g_{c,t}} \tag{4}$$

The fixed-basket (FB) and dynamic-composition (DC) measures retain the baseline calibration and contemporaneous-mix rules, respectively. All changes in Table II use August as the reference month.

### *C. Comparability protocol and counterfactuals*

Four controls precede any comparison. (i) Endpoint alignment: a change is computed only when a series observes both named endpoints; a missing endpoint stays missing, so a source beginning in September sits out an August-to-October comparison. (ii) Frequency aggregation reports observed days per period, and a week needs at least four overlapping days to carry a change. (iii) Within-source statistics use the identical stratum set; cross-source comparisons hold the rule fixed and vary the source. (iv) Product classes stay separate.

Because the sources differ in unit, product coverage and price definition, cross-source agreement is treated as conditional: it supports a finding and stops short of replication, and a common window is necessary for comparison and insufficient for identity. Four counterfactuals probe the mechanism: coverage restriction, leave-one-stratum-out, rank-crossing detection and a same-day window of days 8–30.

## III. EMPIRICAL RESULTS

### *A. Within-panel measurement divergence*

Table II applies the six rules of Section II-B to one sample: the five H100 SXM strata present in August 2026 and again in October 2026. Stratum membership is identical at both endpoints, so entry and exit are ruled out; the supply gauges do change over the window (Section IV-B), which shifts the weights while leaving membership intact. The six rows therefore differ only in how they aggregate the same five stratum prices.

**TABLE II.**
**H100 BENCHMARK CHANGES (AUG–OCT 2026)**

| Statistic | What it reports | Δ (%) |
| --- | --- | ---: |
| Ratio of medians | price of the median-ranked stratum | -16.5 |
| Median of price relatives | the central stratum's own change | +2.5 |
| Matched geometric change | geometric mean of matched relatives | +7.0 |
| Supply-weighted level | current-gauge weighted level | +15.9 |
| Dynamic composition | current-mix level, base denominator | +17.3 |
| Fixed basket | base-mix level | +30.3 |

Same five H100 strata at both endpoints; level ratios and aggregated price relatives are distinct.

The ordering follows from the weights. The fixed basket puts 57% of its base weight on the non-datacenter 8+ stratum, which rose 86.9%, so it reports the largest increase. The cross-sectional median puts all its weight on whichever stratum sits third in the price order, which in October is the datacenter 4–7 stratum, up 2.5%. Every row is defensible; each reports one slice of the same market.

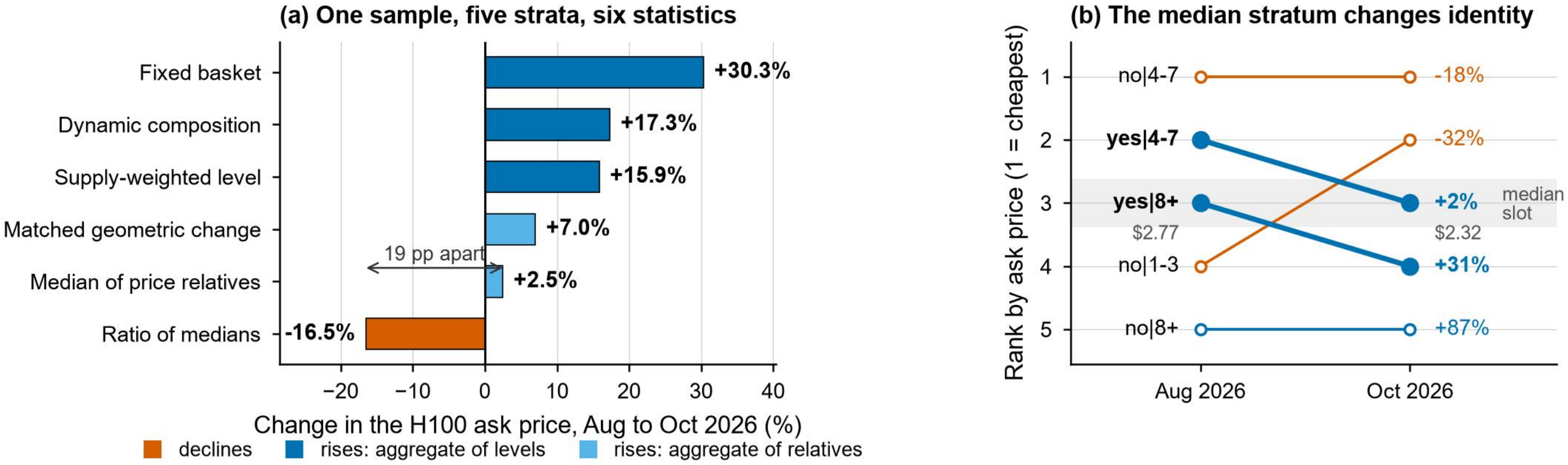

**Fig. 1.** H100 SXM measurement divergence (Aug–Oct 2026): (a) six benchmark changes; (b) stratum price ranks (1 = cheapest). Shading marks the median rank; prices in USD/GPU-hour.

### *B. Rank-induced changes in the median statistic*

Fig. 1(b) shows why the median falls while the aggregates rise. In August the five strata ran from $2.182 to $3.513, the median sitting on the datacenter 8+ stratum at $2.772; in October they ran from $1.785 to $6.566, the median on the datacenter 4–7 stratum at $2.316. Two pairs crossed: the non-datacenter 1–3 stratum fell 31.9% and moved two places toward the cheaper end of the price ordering, and the non-datacenter 8+ stratum rose 86.9% and remained the dearest, widening its lead. The median slot therefore passed from a stratum priced $2.772 to one priced $2.316.

The mechanism belongs to order statistics; this market supplies the occasion. A median of levels reports the price of a particular rank, and the identity of that unit shifts; a median of relatives reports the central unit's own change and is invariant to who occupies which rank. We describe the resulting sign change, with the set of strata held fixed, as a rank-induced reversal. That the two functionals differ is standard [1], [2]; what is specific here is that the divergence is large, sign-reversing, and invisible in entry or exit, because the sample itself was fixed.

### *C. Market-boundary sensitivity*

The boundary matters as much as the rule. On the same panel and window the median change is -16.5% over all five strata, +18.4% over the two datacenter strata, +62.4% over the two 8+ strata and -31.9% over the three non-datacenter strata. A study defining “the GPU market” as datacenter capacity and one defining it as marketplace inventory would report opposite signs for the same quarter. The subsets differ in service level and interconnect, so all three sit equally far from a transaction price; the boundary is a disclosed parameter.

### *D. Cross-source measurement differences*

A cross-source test has to start in September: the S2 weekly series begins in September and the S3 panel ends in September, so each covers one endpoint of the August–October pair. September to October is the only window in which four sources observe the H100 at both ends. Fig. 2 reports eleven series from those four. They span -16.3% to +28.7%, a range of 45.0 percentage points. The two lowest are cross-sectional medians, and the matched changes computed or published for those same two quote sets are both positive (+4.1% and +5.6%).

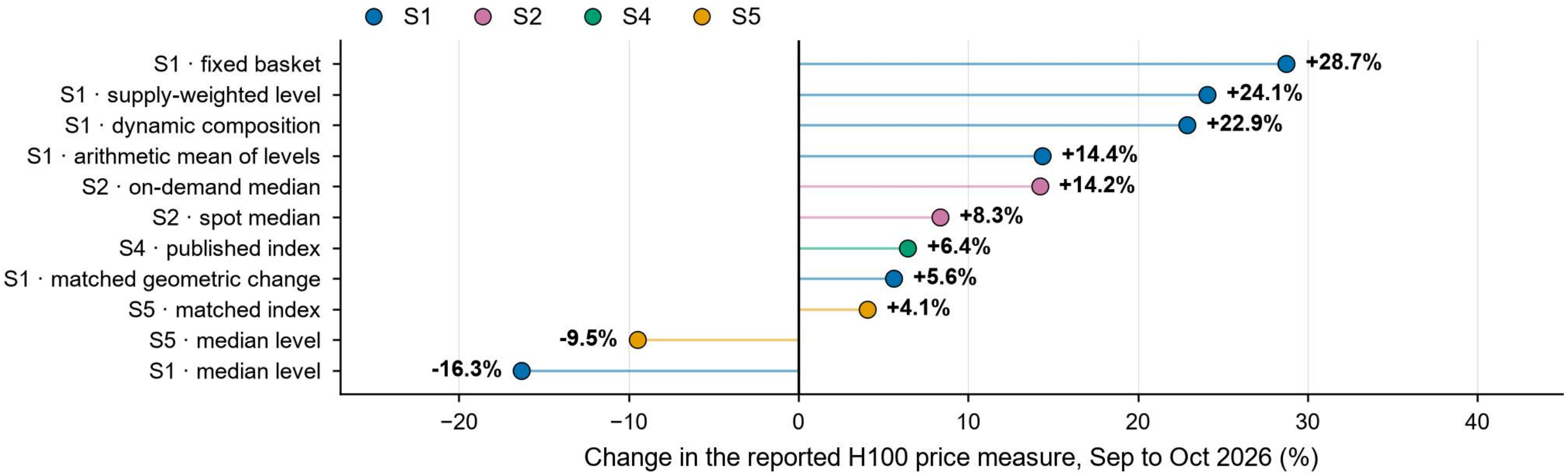

**Fig. 2.** H100 price-change estimates across four heterogeneous sources (Sep–Oct 2026); common dates, different product coverage.

Fig. 2 shares five statistics with Table II; it replaces the median of price relatives with the arithmetic mean of price levels. The six S1 estimates span -16.3% to +28.7%. The two S2 list-price products differ by 5.9 percentage points, while the S4 composite is +6.4%. The combined spread reflects both aggregation rules and heterogeneous product coverage.

## *E. Complementary evidence from a provider-region quote panel*

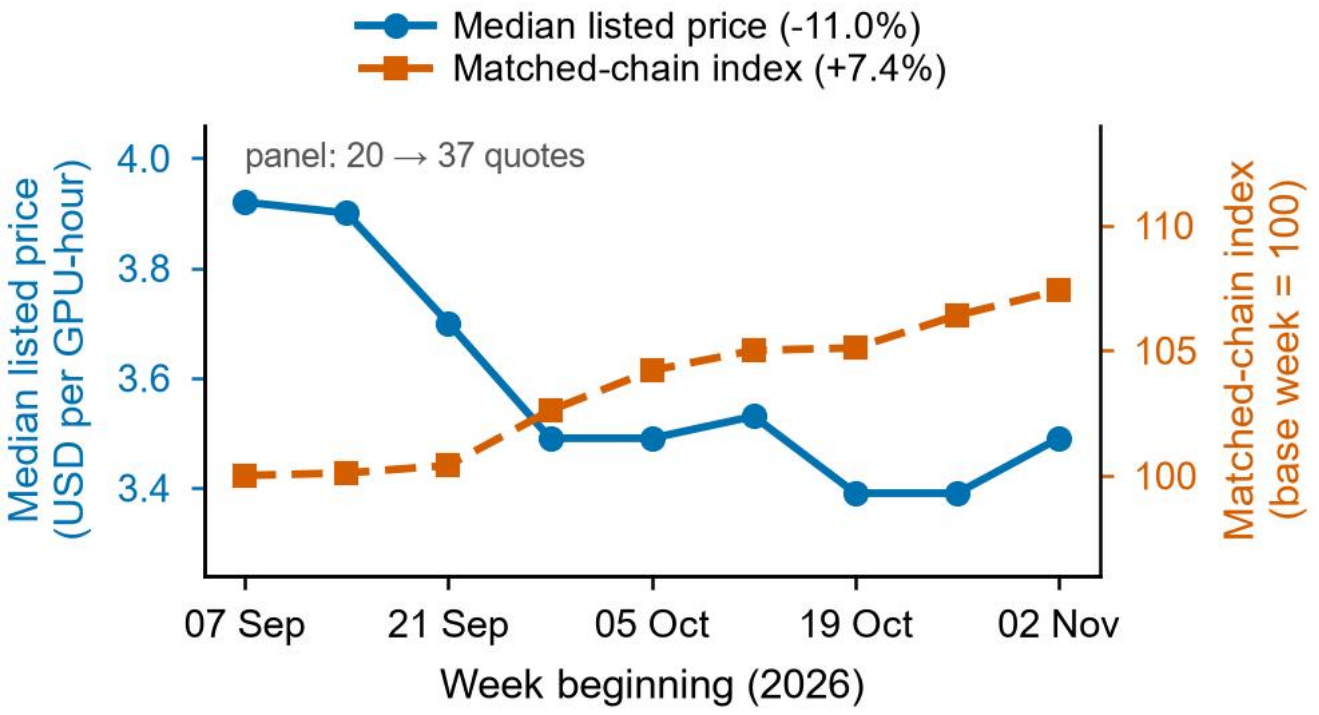

**Fig. 3.** Weekly H100 cross-sectional median and matched index (7 Sep–2 Nov 2026; nine final weeks). Left axis: USD/GPU-hour; right axis: index (base = 100).

A source that reports both statistics itself provides the cleanest internal contrast. In S5, over nine completed weeks, the cross-sectional median listed price falls from $3.92 to $3.49 (-11.0%) while the source-published matched-chain index rises from 100 to 107.4 (+7.4%), and the panel grows from 20 to 37 quotes across 18 to 35 providers (Fig. 3). The mechanism differs from Section III-B: the two statistics describe different objects. The median tracks price levels among whichever quotes are available each week, so it moves as the quote set expands; the matched chain summarizes changes among continuing quote identities, so coverage change and price change can act together. Under the S5 publisher's documented rule [18], each weekly panel retains the latest eligible listed rate per (provider, region) pair, subject to a 48-hour recency criterion. The chain link is the geometric mean of price relatives for pairs observed in both adjacent weeks, multiplied into an index based at 100. New or disappearing pairs generate no matched price relative in that transition; a returning pair contributes again only after consecutive-week observation. We use the published index rather than independently rebuilding its constituent matches.

Across eight week-to-week differences, the gap between the two series correlates with the change in quote count ($r = -0.81$). A separate multiple regression of weekly median change on index change and quote-count change (with an intercept) gives a quote-count coefficient of -0.010, approximately -1.0 percentage point per added quote ($R^2 = 0.64$; $n = 8$). With only eight weekly changes and five residual degrees of freedom, these associations are exploratory, sensitive to individual observations, and cannot identify a causal coverage effect or reliably estimate its magnitude.

A separate S1–S4 comparison shows that cross-source agreement depends on the statistic. Daily changes overlap on 69 days ($r = 0.03$, $n = 68$). Over nine weekly changes, correlations with the S4 index are -0.01 for the S1 median, +0.53 for matched geometric change, +0.73 for the supply-weighted level and +0.74 for the arithmetic mean of levels. The series are too short to separate these descriptive estimates, and low correlation carries little information about source accuracy.

# IV. ROBUSTNESS AND DISCUSSION

## *A. What survives*

The sign split recurs across windows. August to October gives -16.5% against +30.3%; September to October, which admits one further source, gives -16.3% against +28.7%. Both windows contain both signs, and in both the negative series are medians of levels while the positive ones are aggregates of ratios or weighted levels. Restricting all three months to days 8–30, which removes the September truncation, moves the H100 median from -16.3% to -16.0%, so the truncation leaves the sign split intact.

The only source long enough for interval estimates is S3: for the H100 over November 2025 to September 2026 its matched geometric change rises 11.5% with a circular moving-block bootstrap interval of [+5.0%, +20.5%]. The bootstrap resamples blocks of three consecutive month-to-month log changes with 2,000 draws and a fixed seed, wrapping the series circularly [9], [10], and reports the 2.5th and 97.5th percentiles. Of 62 bootstrap intervals computed across sources, rules and models, only three exclude zero, all of them matched-chain series from that panel. Everything else is too short to separate from zero change, and we report intervals only where the sample supports them.

## *B. What holds only in part*

Three results require qualification. First, the positive matched geometric change for the H100 is carried by a single stratum: dropping the non-datacenter 8+ stratum moves it from +7.0% to -6.9%, and that stratum's price rose 86.9% while its supply gauge fell from 607 to 135. The matched aggregate therefore loses its sign under a leave-one-out test, even though the median-versus-aggregate contrast survives it.

Second, the consumer cards. The RTX 3090, 4090 and 5090 rise in all six S1 rule variants between August and October (+32.7% to +72.3%) and fall in all six between September and October (-46.7% to -7.0%). This resembles a robust signal, and the resemblance is superficial: all those series come from a single source, so the comparison rests on one publisher, and the direction depends on the window chosen. We report within-source agreement; a market-wide claim would need a second publisher.

Third, outlier sensitivity. One stratum-day on 12 September 2026 records a price 16.1 times the same-day, same-model median. Screening four such observations changes 12 of 100 rule-window combinations by more than one percentage point, all involving RTX 3090 with September as an endpoint; the RTX 3090 September-to-October median shifts from -16.1% to -1.5%. A single anomalous observation can materially alter a thin-stratum measure.

## *C. Implications and limitations*

A GPU price measure is best read as a triple: coverage, unit and aggregation. A bare number hides all three. Four attributes change the interpretation of a reported change: how many quotes the series contains and how that number moved; whether the change is a ratio of levels or a mean of relatives; whether the unit set is matched across endpoints; and which units the boundary admits. Each belongs to the measurement, and each moves the sign of the change documented here. A benchmark that publishes only a headline change therefore underspecifies its own number; the minimal disclosures it implies are the observation unit and boundary, the coverage count and its change, whether units are matched, and the weighting rule. These mirror the transparency principles applied to financial benchmarks [11] and stop short of any compliance certification.

The limitations are those of the data. Our observations are asks and list prices rather than paid transaction prices. If discounts or contracting terms change over time, posted-price movements need not track prices actually paid; the sign reversals found across alternative measures of the same asks should not be extrapolated to transaction-price indices. Three of the five sources begin in 2025 or later, which limits the common windows and the power of any inference; monthly series carry 9 to 14 observations. S1 aggregates provider identity away, so provider entry and provider repricing are confounded, and S1 and S5 cover different products, so their levels sit on different scales even where their changes align.

## V. Conclusion

Whether GPU rental prices rose or fell in late 2026 depends on the measurement rule at least as much as on the market. On one five-stratum H100 sample with fixed membership, six defensible statistics span -16.5% to +30.3%; the median falls because rank crossings move the median slot to a different stratum, while the underlying observations stay put. A provider-region panel reaches the same contrast through a different mechanism: over nine completed weeks a cross-sectional median of -11.0% and a matched index of +7.4% move in opposite directions while coverage expands from 20 to 37 quotes. The median-versus-matched contrast repeats across sources and windows; the magnitudes vary with the data.

*Data and code availability:* S1 is a licensed third-party grouped export [14]. Source-derived observations are not publicly redistributed; access requires permission from the data provider. The supplementary package supplies the original analysis modules (with portable paths), selected frozen tables, figure data, and scripts for 57 independent numerical checks. Full pipeline reproduction and rerunning the recorded 37- and 128-check validation suites require authorized source inputs. S2–S5 are identified and versioned in [15]–[18].